%% file: root.tex
\documentclass{ifacconf}

\makeatletter
\let\old@ssect\@ssect
\makeatother

\usepackage{amsmath,amssymb,mathtools}
\usepackage{algorithm,algpseudocode}
\usepackage{tabularx,booktabs,multirow}
\usepackage{graphicx}
\usepackage{natbib}
\usepackage[shortlabels]{enumitem}
\usepackage{xcolor}
\usepackage{balance}

\usepackage[hidelinks,bookmarks=false]{hyperref}
\hypersetup{
		colorlinks=true,
		linkcolor=blue!60!black,
		citecolor=blue!60!black,
		urlcolor=blue!60!black,
	}

\makeatletter
\def\@ssect#1#2#3#4#5#6{%
	\NR@gettitle{#6}%
	\old@ssect{#1}{#2}{#3}{#4}{#5}{#6}%
}
\makeatother

\renewcommand{\qed}{\hfill$\square$}

\begin{document}
	\begin{frontmatter}
		
		\title{A unified framework for the theoretical analysis of output-feedback MPC\thanksref{footnoteinfo}}
		
		\thanks[footnoteinfo]{This work was supported by the Deutsche Forschungsgemeinschaft (DFG, German Research Foundation), Project 426459964.}
		
		\author{Julian D. Schiller}, \author{Philipp Buschermöhle}, \author{Matthias A. Müller}
		
		\address{Leibniz University Hannover, Institute of Automatic Control\\
			(e-mail: schiller@irt.uni-hannover.de)}

		\begin{abstract}
			This paper presents a unified theoretical framework for the analysis of nonlinear output-feedback model predictive control (MPC) based on moving horizon estimation.
			We consider three schemes that differ in how the underlying estimation and control problems are coupled: sequential optimization and joint optimization with either hard or soft coupling. The latter replaces the equality constraint between the state estimate and the nominal initial state imposed by hard coupling with a penalty on their discrepancy.
			We characterize the mutual influence of estimation and control in terms of an interconnected comparison system, for which we derive small-gain conditions ensuring recursive feasibility, constraint satisfaction, and robust local stability of the resulting closed loop.
			Under a suitable detectability condition and standard terminal ingredients, we thus provide constructive guidelines for selecting the design parameters of all three schemes. A numerical example illustrates the practical applicability of the theoretical framework and the benefits of soft coupling in terms of feasibility and estimation accuracy.
		\end{abstract}
		
		
	\end{frontmatter}
	
	\section{Introduction}\label{sec:intro}
	
	Model predictive control (MPC) is a well-established method for the state-feedback control of constrained nonlinear systems \citep{Mayne2000}.
	In practice, however, the system state is often not directly measured, requiring its reconstruction from available input and output data.
	Classical approaches to output-feedback MPC rely on state observers, such as Luenberger observers \citep{Lee2001,Mayne2006} or high-gain observers \citep{Findeisen2003}.
	For nonlinear systems, the interplay between estimation and control is particularly relevant, as a separation principle generally does not hold \citep{Findeisen2003,Hovd2005}.
	Here, combining MPC with moving horizon estimation (MHE) provides a natural setting, as both methods are based on finite-horizon optimization.
	MHE explicitly accounts for nonlinear dynamics and constraints and admits robust stability guarantees under suitable detectability conditions \citep{Rawlings2017,Schiller2023c}.
	This raises the question of how to couple the estimation and control problems and how this coupling affects closed-loop stability.

	A natural approach is to solve the estimation and control problems \emph{sequentially} \citep{Zhang2013a,Koehler2021}.
	Initializing the nominal control prediction at the state estimate may, however, render the MPC problem infeasible, particularly in the presence of estimation errors.
	Alternatively, estimation and control can be optimized jointly over their respective past and future horizons.
	Existing approaches employ, e.g., min--max formulations that explicitly account for state uncertainty and disturbances \citep{Copp2017,Badfar2024} or weighted combinations of the corresponding objectives \citep{Deniz2023}.
	When using nominal predictions, joint optimization over a common state trajectory can improve feasibility.
	However, such a \emph{hard coupling} may compromise estimation accuracy, as it restricts the state estimate to the feasible set of the nominal control problem.
	To overcome this limitation, we consider a joint formulation with \emph{soft coupling} by introducing the initial state of the nominal prediction as an additional decision variable, while penalizing its deviation from the state estimate in the objective.
	This provides additional flexibility in balancing estimation accuracy, control performance, and feasibility.
	The idea of optimizing over the nominal initial state is closely related to existing robust MPC approaches, including tube-based formulations \citep{Mayne2005,Mayne2006,Koehler2021} and the recent MPC framework of \citet{Koehler2027} for systems subject to unbounded disturbances.
	
	Related theoretical results address the robustness of MPC with respect to state measurement errors \citep{Roset2008}, the stability of MHE-based feedback control for linear constrained systems using small-gain arguments \citep{Yang2023}, and the combination of MHE with a given state-feedback controller for uncertain nonlinear systems \citep{Guo2025a}.
	In contrast, we develop a unified theoretical framework for analyzing the three coupling mechanisms introduced above under common assumptions.
	By explicitly characterizing the mutual influence of estimation and control, we derive an interconnected comparison system and establish small-gain conditions ensuring recursive feasibility, constraint satisfaction, and local exponential input-to-state stability of the resulting closed loop.
	These results characterize the inherent robustness of the considered nominal output-feedback MPC schemes without employing constraint tightening.
	Based on exponential detectability and standard terminal ingredients, we provide constructive design conditions for the estimation horizon and the coupling weights for any fixed control horizon.
	For a nonlinear chemical reactor example, we demonstrate how the developed theory guides the selection of practical design parameters for all three output-feedback MPC schemes.
	Moreover, we illustrate how soft coupling can improve feasibility without compromising estimation accuracy or closed-loop control performance.
	
	\textit{Notation.}
	The set of non-negative integers is denoted by $\mathbb{N}:=\{0,1,2,\ldots\}$.
	The interval notation $[a,b]$ with time indices $a,b\in\mathbb{N}$ refers to integers.
	For symmetric matrices $A$ and $B$, we write $A\succ B$ ($A\succeq B$) if $A-B$ is positive definite (positive semidefinite). The Euclidean norm is denoted by $\|\cdot\|$, and $\|x\|_A:=\sqrt{x^\top Ax}$ for $A\succeq 0$. For symmetric matrices $A$ and $B\succ 0$, $\lambda_{\max}(A,B)$ denotes the largest generalized eigenvalue of the matrix pair $(A,B)$.
	
	\section{Setup}
	
	\subsection{System description and assumptions}
	We consider nonlinear uncertain discrete-time systems
	\begin{subequations}
		\label{eq:sys}
		\begin{align}
			x_{t+1}&=f(x_t,u_t,w_t), \label{eq:sys_x}\\
			y_t&=h(x_t,u_t) + v_t, \label{eq:sys_y}
		\end{align}
	\end{subequations}
	with discrete time $t\in\mathbb{N}$, state $x_t\in\mathbb{R}^{n}$, control $u_t\in\mathbb{R}^{m}$, and output measurement $y_t\in\mathbb{R}^{p}$.
	The system is subject to unknown process disturbances $w_t\in\mathbb{R}^{q}$ and measurement noise $v_t\in\mathbb{R}^{p}$. The dynamics and measurement equation are described by nonlinear functions $f:\mathbb{R}^n\times\mathbb{R}^m\times\mathbb{R}^q\rightarrow \mathbb{R}^n$ and $h:\mathbb{R}^n\times\mathbb{R}^m\rightarrow\mathbb{R}^p$. We denote the nominal dynamics by $f_0(x,u) := f(x,u,0)$.
	The goal is to stabilize the origin of the nominal system while ensuring that states and controls remain in the admissible sets $\mathbb{X}\subseteq\mathbb{R}^n$ and $\mathbb{U}\subseteq\mathbb{R}^m$, respectively. The disturbances are assumed to belong to $\mathbb{W}\subseteq\mathbb{R}^q$.
	
	\begin{assum}[System regularity]\label{ass:regularity}
		The functions $f$ and $h$ are continuous and satisfy  $f(0,0,0) = 0$ and $h(0,0) = 0$. The sets $\mathbb{X}$, $\mathbb{W}$, and $\mathbb{U}$ contain the origin.
		Furthermore, there exist $G\succ0$ and $L_x,L_w>0$ such that
		\begin{equation}
			\|f(x,u,w)-f(z,u,0)\|_G \leq L_x\|x-z\|_G + L_w\|w\|
		\end{equation}
		for all $x,z\in\mathbb{X}$ and all $w\in\mathbb{W}$ uniformly in $u\in\mathbb{U}$.
	\end{assum}
	
	For the control objective, we consider a continuous stage cost $\ell:\mathbb X\times\mathbb U\to\mathbb R_{\geq0}$ satisfying $\ell(0,0)=0$ and $\ell(x,u)\geq \|x\|_{Q_{\mathrm{c}}}^2$ for some $Q_{\mathrm{c}}\succ0$ for all $(x,u)\in\mathbb{X}\times\mathbb{U}$.
	
	\begin{assum}[Terminal ingredients]\label{ass:terminal}
		There exist a terminal set $\mathbb X_f\subseteq\mathbb X$ with $0\in\operatorname{int}(\mathbb X_f)$, a continuous terminal cost $V_f:\mathbb X_f\to\mathbb R_{\geq0}$ with $V_f(0)=0$, and a terminal control law $\kappa_f:\mathbb X_f\to\mathbb U$ such that, for all $x\in\mathbb X_f$, $f_0(x,\kappa_f(x))\in\mathbb X_f$ and
		\begin{equation}\label{eq:Vf}
			V_f(f_0(x,\kappa_f(x)))-V_f(x) \leq-\ell(x,\kappa_f(x)).
		\end{equation}
	\end{assum}
	
	Such terminal ingredients are standard in nonlinear MPC and can be constructed under suitable stabilizability conditions \citep{Mayne2000,Rawlings2017}.

	We additionally impose the following regularity properties.
	
	\begin{assum}[Cost regularity]\label{ass:costs}
		There exists an open neighborhood $\mathcal{O}\subseteq\mathbb X_f$ of the origin and $Q_\ell,Q_f\succ0$ such that $|\sqrt{\ell(x,u)} - \sqrt{\ell(z,u)}|\leq \|x-z\|_{Q_\ell}$ and $|\sqrt{V_f(x)} - \sqrt{V_f(z)}|\leq \|x-z\|_{Q_f}$ for all $x,z\in\mathcal{O}$ uniformly in $u\in\mathbb U$.
	\end{assum}
	
	Assumption~\ref{ass:costs} directly holds for quadratic costs with $\mathcal{O} = \operatorname{int}(\mathbb X_f)$ and, more generally, for squared norms of maps that are locally Lipschitz in $x$ uniformly in $u\in\mathbb{U}$.
	
	In line with recent stability theory for nonlinear MHE, we characterize exponential detectability in terms of an incremental input/output-to-state stability (i-IOSS) Lyapunov function, for which systematic construction methods are available \citep{Rawlings2017,Schiller2023c}.
	
	\begin{assum}[Exponential detectability] \label{ass:IOSS}
		\ \ There exist matrices $P\succ0$, $Q,R\succeq0$ and a constant $\eta\in(0,1)$ such that $W(x_1,x_2):=\|x_1-x_2\|_P^2$ satisfies
		\begin{equation}\label{eq:IOSS_decrease}
			\begin{aligned}
				W(x_1^+,x_2^+) &\leq \eta W(x_1,x_2) + \|w_1-w_2\|^2_Q \\
				&\quad + \| h(x_1,u)- h(x_2,u)\|^2_R
			\end{aligned}
		\end{equation}
		for all $x_1,x_2\in\mathbb{X}$ and $w_1,w_2\in\mathbb{W}$, uniformly for all $u\in\mathbb{U}$, where $x_i^+ = f(x_i,u,w_i)$, $i=1,2$.
	\end{assum}
	
	\subsection{Output-feedback model predictive control} \label{sec:mhe-mpc-schemes}
	
	Given an estimation horizon $M\geq1$ and a control horizon $N\geq1$, we introduce the respective decision variables
	\begin{align}
		\hat{\mathbf z}_t &:=
		\big(\hat x_{t-M:t|t},\,\hat w_{t-M:t-1|t}\big) \in\mathbb{X}^{M+1}\times\mathbb{W}^M=:\hat{\mathbb{Z}}_M,\label{eq:z_hat}\\
		\bar{\mathbf z}_t &:=
		\big(\bar x_{t:t+N|t},\,\bar u_{t:t+N-1|t}\big)\in \mathbb{X}^{N+1}\times\mathbb{U}^N=:\bar{\mathbb{Z}}_N. \label{eq:z_bar}
	\end{align}
	The estimation and control costs are defined as
	\begin{align}
			J_{M,t}^{\mathrm e}(\hat{\mathbf z}_t)
			& =\sum_{k=t-M}^{t-1}\eta^{t-k-1}
			\left(
			\|\hat w_{k|t}\|_Q^2 +
			\|h(\hat x_{k|t},u_k)-y_k\|_R^2
			\right)\nonumber \\
			&\quad +\eta^MW(\hat x_{t-M|t},\pi_{t-M}), \label{eq:cost_mhe}\\[1ex]
			J_{N,t}^{\mathrm c}(\bar{\mathbf z}_t)
			&=
			\sum_{k=t}^{t+N-1}
			\ell(\bar x_{k|t},\bar u_{k|t})
			+V_f(\bar x_{t+N|t}). \label{eq:cost_mpc}
	\end{align}
	The estimation cost~\eqref{eq:cost_mhe} employs a fading-memory design in prediction form (i.e., using measurements up to time $t-1$) based on the i-IOSS Lyapunov function $W$ and the parameters $\eta$, $Q$, and $R$ from Assumption~\ref{ass:IOSS}, following \cite{Schiller2023c}. This allows the coupled optimization to be performed during the preceding sampling interval, so that the control $u_t$ is available at time $t$.
	Here, $\pi_{t-M}$ denotes a prior estimate of $x_{t-M}$, whose update is specified below.
	The control cost~\eqref{eq:cost_mpc} is the standard finite-horizon MPC objective comprising the stage cost $\ell$ introduced above and the terminal cost $V_f$ from Assumption~\ref{ass:terminal}.
	
	We consider three output-feedback MPC schemes. They differ in how the current state estimate $\hat x_{t|t}$ is selected and how it initializes the nominal prediction. To introduce the common structure, we first state the joint problem with soft coupling and weights $\lambda_{\mathrm e},\lambda_{\mathrm s}>0$ and $P_\mathrm{s}\succ0$.
	\begin{subequations}\label{eq:optim}
		\begin{align}
			& \hspace{-6.3ex}\min_{\hat{\mathbf z}_t\in\hat{\mathbb{Z}}_M,\bar{\mathbf z}_t\in\bar{\mathbb{Z}}_N} 
			\lambda_{\mathrm{e}}J_{M,t}^{\mathrm e}(\hat{\mathbf z}_t)
			+J_{N,t}^{\mathrm c}(\bar{\mathbf z}_t)
			+\lambda_{\mathrm{s}}\|\hat x_{t|t}{\,-\,}\bar x_{t|t}\|^2_{P_\mathrm{s}}\label{eq:optim:objective}\\
			\text{s.t.}\quad
			&\hat x_{k+1|t}=f(\hat x_{k|t},u_k,\hat w_{k|t}), \quad k\in[t-M,t-1],\label{eq:optim:x_hat}\\
			&\bar x_{k+1|t}=f_0(\bar x_{k|t},\bar u_{k|t}), \quad k\in[t,t+N-1],\label{eq:optim:x_bar}\\
			&\bar x_{t+N|t}\in\mathbb X_f.\label{eq:optim:Xf}
		\end{align}
	\end{subequations}

	\emph{Sequential MHE--MPC.}
	Minimize $J_{M,t}^{\mathrm e}(\hat{\mathbf z}_t)$ over $\hat{\mathbf z}_t\in\hat{\mathbb Z}_M$ subject to \eqref{eq:optim:x_hat}. Given an optimal solution $\hat{\mathbf{z}}^*_t$, minimize $J_{N,t}^{\mathrm c}(\bar{\mathbf z}_t)$ over $\bar{\mathbf{z}}_t\in\bar{\mathbb Z}_N$ subject to \eqref{eq:optim:x_bar}, \eqref{eq:optim:Xf}, and $\bar x_{t|t}=\hat x_{t|t}^*$.
	
	\emph{Joint MHE--MPC with hard coupling.}
	Solve \eqref{eq:optim} subject to the additional equality constraint $\bar x_{t|t}=\hat x_{t|t}$.
	
	\emph{Joint MHE--MPC with soft coupling.}
	Solve \eqref{eq:optim} as stated.
	
	For all three schemes, at each time $t\geq M$, we use the prior $\pi_{t-M}:=\hat x_{t-M}$. Given an optimal estimation trajectory $\hat{\mathbf z}_t^*$, we set $\hat x_t:=\hat x_{t|t}^*$ and, given the corresponding optimal control trajectory $\bar{\mathbf z}_t^*$, apply $u_t:=\bar u_{t|t}^*$.
	
	We emphasize that joint optimization can enlarge the feasible set for output-feedback MPC. In particular, for given history data and prior estimate, feasibility of the sequential scheme implies feasibility of the joint scheme with hard coupling, which further implies feasibility of the joint scheme with soft coupling. Moreover, as the nominal MPC problem is feasible at the origin, the soft-coupled scheme is feasible whenever the MHE problem is feasible.
	
	Throughout, we assume that all optimization problems considered attain their minima whenever feasible. The subsequent stability analysis considers the closed loop for $t\geq M$.
	We hence assume a suitable warm-up phase producing the required admissible history of past data.
	
	\begin{assum}[Initialization]\label{ass:initialization}
		There exist input and output data $u_{0:M-1}$ and $y_{0:M-1}$ of system~\eqref{eq:sys} and estimates $\hat{x}_{0:M-1}$ with $(x_k,u_k)\in\mathbb{X}\times\mathbb{U}$ for all $k\in[0,M-1]$.
	\end{assum}
	
	\section{Theoretical analysis}
	
	\subsection{Preliminary results}	
	Consider the nominal time-invariant MPC value function, omitting the conditioning index in the decision variables:
	\begin{equation}
		V_N(x) := \min \big\{ J_{N,0}^\mathrm{c}(\bar{\mathbf{z}}) \mid \bar{\mathbf{z}}\in\bar{\mathbb{Z}}_N, \eqref{eq:optim:x_bar}, \eqref{eq:optim:Xf}, \bar{x}_0{\,=\,}x\big\}.\label{eq:nominal_mpc}
	\end{equation}
	We adopt the standard convention that $V_N(x)=+\infty$ whenever the problem~\eqref{eq:nominal_mpc} is infeasible at $x$.
	We define the feasible set $\mathbb{X}_N:=\{x\in\mathbb{X}\mid V_N(x)<\infty\}$ and denote the set of minimizers of~\eqref{eq:nominal_mpc} by $\arg V_N(x)$.
	For $x\in\mathbb{X}_N$ and an arbitrarily chosen minimizer $\bar{\mathbf z}^*\in\arg V_N(x)$, the nominal MPC feedback law is then defined by $\mu_N(x):=\bar u_0^*$.
	
	The subsequent analysis requires local Lipschitz continuity of $S_N:=\sqrt{V_N}$. Similar regularity conditions have also been employed in the stability analysis of nonlinear MPC; see, e.g., \citet[Ass.~3, Rem.~4]{Zanelli2021}.
	The following lemma establishes this property under Assumptions~\ref{ass:regularity}--\ref{ass:costs} and is proven in Appendix~\ref{app:regularity_V}.

	\begin{lem}[Regularity of $S_N$]\label{lem:regularity_V}
		Let Assumptions~\ref{ass:regularity}--\ref{ass:costs} hold. For each fixed $N\geq 1$, there exists an open neighborhood $\mathcal{N}\subseteq\mathcal{O}$ of the origin and a matrix $H_N\succ0$ such that
		\begin{equation}\label{eq:regularity_V}
			|S_N(x)-S_N(z)|\leq \|x-z\|_{H_N} \quad \forall x,z\in\mathcal{N}.
		\end{equation}
	\end{lem}
	
	\begin{rem}\label{rem:regularity_V}
		The matrix $H_N$ can be constructed recursively, starting from $H_0=Q_f$ and requiring, for all $j\in[0,N-1]$,
		\begin{equation}\label{eq:Hj}
			\|x-z\|_{Q_\ell}^2 +\|f_0(x,u)-f_0(z,u)\|_{H_j}^2 \leq\|x-z\|_{H_{j+1}}^2
		\end{equation}
		for all $x,z\in\mathcal{O}$, $u\in\mathbb U$.
		By Assumption~\ref{ass:regularity}, the choice $H_{j+1}=Q_\ell+L_x^2\lambda_{\max}(H_j,G)G$ is always valid.
		However, less conservative bounds can be obtained by directly verifying~\eqref{eq:Hj} over the relevant sets.
		Moreover, in the practically relevant case of continuously differentiable dynamics, quadratic costs $\ell(x,u)=\|x\|_{Q_c}^2+\|u\|_{R_c}^2$, and $V_f(x)=\|x\|_{P_f}^2$, $Q_c,R_c,P_f\succ0$, linear terminal feedback, and $0\in\operatorname{int}(\mathbb U)$, one can obtain $H_N=cP_f$ for any $c>1$ and all $N\geq1$ on a common neighborhood independent~of~$N$ by adapting the proof of Lemma~\ref{lem:regularity_V} using an incrementally stabilizing feedback law \citep{Koehler2020d}. If~\eqref{eq:Vf} holds with a quadratic margin, one can even take $c=1$. See Appendix~\ref{app:regularity_V} for details.
	\end{rem}
	
	The following result summarizes properties of the nominal MPC problem~\eqref{eq:nominal_mpc} under state measurements.
	
	\begin{lem} \label{lem:mpc}
		Let Assumption~\ref{ass:terminal} hold. Then, the MPC problem is recursively feasible for all $x\in\mathbb{X}_N$ and satisfies
		\begin{equation}\label{eq:mpc_decrease_l}
			V_N(f_0(x,\mu_N(x))) - V_N(x) \leq -\ell(x,\mu_N(x)).
		\end{equation}
		If, additionally, there exists an open neighborhood $\mathcal{N}\subseteq\mathbb{X}_N$ of the origin and $Q_\mathrm{v}\succ0$ such that $V_N(x)\leq \|x\|^2_{Q_\mathrm{v}}$ for all $x\in\mathcal{N}$, then
		\begin{equation}
			V_N(f_0(x,\mu_N(x))) \leq \rho V_N(x) \quad \forall x\in\mathcal{N}, \label{eq:mpc_decrease_rho}
		\end{equation}
		where $\rho:=1-1/\lambda_{\max}(Q_\mathrm{v},Q_\mathrm{c}) \in[0,1)$.
	\end{lem}
	
	Lemma~\ref{lem:mpc} is a standard result for MPC with terminal ingredients \citep{Mayne2000}; \eqref{eq:mpc_decrease_rho} follows from \eqref{eq:mpc_decrease_l} using $V_N(x)\leq\|x\|_{Q_\mathrm{v}}^2{\leq\,}\lambda_{\max}(Q_\mathrm{v},Q_c)\ell(x,u)$.
	Under Assumption~\ref{ass:costs}, we can take $Q_\mathrm{v}= Q_f$ since $V_N(x)\leq V_f(x)\leq\|x\|_{Q_f}^2$ locally.
	Alternatively, one may directly verify a local quadratic upper bound on $V_N$.
	
	In the following, let $\mathcal{N}\subset\mathbb{X}_N$ be an open neighborhood of the origin on which \eqref{eq:regularity_V} and~\eqref{eq:mpc_decrease_rho} hold.
	While Assumptions~\ref{ass:regularity}--\ref{ass:costs} ensure the existence of such a neighborhood $\mathcal{N}\subseteq\mathbb{X}_f$ by Lemmas~\ref{lem:regularity_V} and~\ref{lem:mpc}, the following results also hold for larger sets $\mathcal{N}$ satisfying both \eqref{eq:regularity_V} and~\eqref{eq:mpc_decrease_rho}.

	\subsection{Joint analysis and comparison system}
	
	To analyze the interconnection between the estimation and control problems, we define
	\begin{equation*}
		S_t:=S_N(x_t), \quad
		E_t:=\sqrt{W(\hat{x}_t,x_t)} =\|\hat{x}_t-x_t\|_P, \quad
		t\in\mathbb{N}.
	\end{equation*}
	
	\begin{lem}[Estimation]\label{lem:estimation}
		Let Assumption~\ref{ass:IOSS} hold. Consider some $t\geq M$ such that the true history over the estimation horizon is admissible and $x_t\in\mathbb{X}_N$.
		Then,
		\begin{equation}\label{eq:estimation_bound}
			E_t \leq \sqrt{\eta^M E_{t-M}^2+D_t} + \sqrt{\eta^M E_{t-M}^2+\beta S_t^2+D_t},
		\end{equation}
		where $\beta:=0$ for sequential MHE--MPC, and $\beta:=1/\lambda_e$ for joint MHE--MPC with either hard or soft coupling, and
		\begin{equation}\label{eq:Dt}
			D_t:=\sum_{k=t-M}^{t-1}\eta^{t-k-1}
			\left(\|w_k\|_Q^2+\|v_k\|_R^2\right).
		\end{equation}
	\end{lem}
	
	\begin{pf}
		As $\hat{x}_t=\hat{x}_{t|t}^*$, Assumption~\ref{ass:IOSS} allows us to apply~\eqref{eq:IOSS_decrease} along the optimal and true state sequences, yielding
		\begin{align*}
			E_t^2 
			&\leq \eta^M\|\hat{x}_{t-M|t}^*-x_{t-M}\|^2_P+\sum_{k=t-M}^{t-1}\eta^{t-k-1}\|\hat{w}_{k|t}^*-w_k\|^2_Q \\
			&\quad
			+\sum_{k=t-M}^{t-1}\eta^{t-k-1}\|h(\hat{x}^*_{k|t},u_k)-h(x_k,u_k)\|^2_R.
		\end{align*}
		
		Adding and subtracting the prior estimate $\pi_{t-M}=\hat{x}_{t-M}$ and the measurements $y_k$ in the respective terms, taking the square root, applying~\eqref{eq:triangle}, and using the definition of the estimation cost~\eqref{eq:cost_mhe} yields
		\begin{equation}\label{eq:proof_estimation}
			E_t\leq \sqrt{J^\mathrm{e}_{M,t}(\boldsymbol{\hat{z}}_t^*)} +\sqrt{\eta^ME_{t-M}^2+D_t}.
		\end{equation}
		Now consider
		\begin{equation}
			\hat{\mathbf z}_t^\mathrm{c} := (x_{t-M:t},\, w_{t-M:t-1}), \quad \bar{\mathbf{z}}_t^\mathrm{c} \in \arg V_N(x_t). \label{eq:candidate}
		\end{equation}		
		Since the true history is admissible and $x_t\in\mathbb{X}_N$ by assumption, these choices are feasible candidates for their respective optimization problems in~\eqref{eq:optim} and in~\eqref{eq:nominal_mpc}.
		In particular, since $\hat{x}^\mathrm{c}_{t|t}=\bar{x}^\mathrm{c}_{t|t}=x_t$, the coupling cost vanishes.
		Thus, $J^\mathrm{e}_{M,t}(\hat{\mathbf{z}}_t^\mathrm{c}) = \eta^{M}E_{t-M}^2+D_t$ and $J^\mathrm{c}_{N,t}(\bar{\mathbf{z}}_t^\mathrm{c})= S_t^2$.
		Hence, exploiting the respective optimality properties of the three schemes considered in Section~\ref{sec:mhe-mpc-schemes} and non-negativity of the individual cost terms, we obtain
		\begin{align*}
			J^\mathrm{e}_{M,t}(\hat{\mathbf{z}}_t^*)
			&\leq J^\mathrm{e}_{M,t}(\hat{\mathbf{z}}_t^\mathrm{c})
			+\beta J^\mathrm{c}_{N,t}(\bar{\mathbf{z}}_t^\mathrm{c})\\
			&= \eta^ME_{t-M}^2+D_t+\beta S_t^2
		\end{align*}
		with the scheme-dependent parameter $\beta$ as defined in the lemma statement.
		Combining this with~\eqref{eq:proof_estimation} establishes the claim. \qed
	\end{pf}

	We consider constants $L_e,L_s,L_d>0$ such that
	\begin{align}
		\|f_0(x,u)-f_0(z,u)\|_{H_N} &\leq L_e\|x-z\|_P, \label{eq:L_e}\\
		\|f_0(x,u)-f_0(z,u)\|_{H_N} &\leq L_s\|x-z\|_{P_\mathrm{s}}, \label{eq:L_s}\\
		\|f(x,u,w)-f_0(x,u)\|_{H_N} &\leq L_d\|w\|, \label{eq:L_d}
	\end{align}
	for all $x,z\in\mathcal{N}$, $w\in\mathbb{W}$, and $u\in\mathbb{U}$.
	By Assumption~\ref{ass:regularity}, particular choices of these constants are
	\begin{align*}
		L_e &= L_x\sqrt{\lambda_{\max}(H_N,G) \lambda_{\max}(G,P)},\\
		L_s &= L_x\sqrt{\lambda_{\max}(H_N,G) \lambda_{\max}(G,P_\mathrm{s})},\\
		L_d &= L_w\sqrt{\lambda_{\max}(H_N,G)}.
	\end{align*}
	However, less conservative bounds may be obtained by directly verifying~\eqref{eq:L_e}--\eqref{eq:L_d} over the respective sets.

	\begin{lem}[Control]\label{lem:control}
		Let Assumptions~\ref{ass:regularity}--\ref{ass:costs} hold.
		Consider a time $t\geq M$ such that the selected scheme admits a solution and suppose that
		\begin{equation}\label{eq:local_condition}
			x_t,\hat{x}_t,\bar{x}^*_{t|t}, x_{t+1},\bar{x}^*_{t+1|t}\in\mathcal{N}.
		\end{equation}
		Then,
		\begin{equation}\label{eq:control_bound}
			S_{t+1}\leq \alpha S_t+\big(\alpha\sqrt{\lambda_{\max}(H_N,P)}+L_e\big) E_t+L_d\|w_t\|,
		\end{equation}
		where $\alpha:=\sqrt{\rho}$ for sequential MHE--MPC and joint MHE--MPC with hard coupling, and $\alpha:=\sqrt{\rho+L_s^2/\lambda_s}$ for joint MHE--MPC with soft coupling.
	\end{lem}
	
	\begin{pf}
		First, note that, for all three schemes considered in Section~\ref{sec:mhe-mpc-schemes}, the optimal input sequence $\bar{u}^*_{t:t+N-1|t}$ is also optimal for~\eqref{eq:nominal_mpc} at $\bar{x}^*_{t|t}$.
		Furthermore, in the case of joint MHE--MPC with soft coupling, the corresponding control initial state for a fixed optimal estimate $\hat{x}_t$ solves
		\begin{equation*}
			\bar{x}^*_{t|t}\in\arg\min_{x\in\mathbb{X}_N} \left\{V_N(x)+\lambda_s\|\hat{x}_t-x\|^2_{P_\mathrm{s}}\right\}.
		\end{equation*}
		Using optimality, the coupling cost vanishes for the candidate $\hat{x}_t\in\mathbb{X}_N$, leading to
		\begin{equation}\label{eq:conditional_optimality}
			V_N(\bar{x}^*_{t|t}) +\lambda_s\|\hat{x}_t-\bar{x}^*_{t|t}\|^2_{P_\mathrm{s}}
			\leq V_N(\hat{x}_t).
		\end{equation}
		Since $x_{t+1},\bar{x}^*_{t+1|t}\in\mathcal{N}$, we can apply~\eqref{eq:regularity_V} and obtain
		\begin{equation*}
			S_N(x_{t+1}) \leq S_N(\bar{x}^*_{t+1|t}) +\|x_{t+1}-\bar{x}^*_{t+1|t}\|_{H_N}.
		\end{equation*}
		By using the nominal exponential MPC decrease in~\eqref{eq:mpc_decrease_rho} and observing that $x_{t+1}$ and $\bar{x}^*_{t+1|t}$ result from the same control input, we further have that
		\begin{equation*}
			S_N(x_{t+1}) \leq \sqrt{\rho}S_N(\bar{x}^*_{t|t})+\|f(x_t,u_t,w_t) -f_0(\bar{x}^*_{t|t},u_t)\|_{H_N}.
		\end{equation*}
		Adding and subtracting $f_0(x_t,u_t)$ and $f_0(\hat{x}_t,u_t)$, applying the triangle inequality, and using~\eqref{eq:L_e}--\eqref{eq:L_d} leads to
		\begin{align}
			S_N(x_{t+1})
			&\leq \sqrt{\rho}S_N(\bar{x}^*_{t|t})
			+L_s\|\hat{x}_t-\bar{x}^*_{t|t}\|_{P_\mathrm{s}}\nonumber\\
			&\quad+L_e\|\hat{x}_t-x_t\|_P
			+L_d\|w_t\|.
			\label{eq:proof_control}
		\end{align}
		For sequential MHE--MPC and hard coupling, we have $\bar{x}^*_{t|t}=\hat{x}_t$.
		For soft coupling, define $a^\top:=\big(\sqrt{\rho},\,L_s/\sqrt{\lambda_s}\big)$ and $b^\top:=\big(S_N(\bar{x}^*_{t|t}), \sqrt{\lambda_s}\|\hat{x}_t-\bar{x}^*_{t|t}\|_{P_\mathrm{s}}\big)$.
		Using the Cauchy--Schwarz inequality and~\eqref{eq:conditional_optimality}, we obtain $a^\top b \leq\|a\|\|b\|\leq\sqrt{\rho+L_s^2/\lambda_s}S_N(\hat{x}_t)$.
		Thus,~\eqref{eq:proof_control} yields
		\begin{equation}\label{eq:proof_control_2}
			S_{t+1}\leq\alpha S_N(\hat{x}_t)+L_e E_t+L_d\|w_t\|
		\end{equation}
		for all three schemes, with $\alpha$ as defined in the lemma statement.
		Due to the Lipschitz property of $S_N$ from Lemma~\ref{lem:regularity_V} and $\hat{x}_t,x_t\in\mathcal{N}$, it holds that
		\begin{align*}
			S_N(\hat{x}_t)
			&\leq S_N(x_t)+\|\hat{x}_t-x_t\|_{H_N}\\
			&\leq S_t+\sqrt{\lambda_{\max}(H_N,P)}E_t,
		\end{align*}
		which, in combination with~\eqref{eq:proof_control_2}, establishes the claim. \qed
	\end{pf}
	
	\begin{table}[t]
		\centering
		\caption{
			Scheme-dependent parameters of the interconnected system \eqref{eq:comparison_control}--\eqref{eq:comparison_estimation}.
			}
		\label{tab:scheme_parameters}
		\renewcommand{\arraystretch}{1.4}
		\begin{tabularx}{\columnwidth}
			{*{3}{>{\centering\arraybackslash}X}}
			\toprule
			Scheme & $\alpha$ & $\beta$\\
			\midrule
			Sequential & $\sqrt{\rho}$ & $0$\\
			Joint hard & $\sqrt{\rho}$ & $1/\lambda_e$\\
			Joint soft & $\sqrt{\rho+L_s^2/\lambda_s}$ & $1/\lambda_e$\\
			\bottomrule
		\end{tabularx}
	\end{table}
	
	Lemmas~\ref{lem:estimation} and \ref{lem:control} lead to the interconnected system
	\begin{align}
		S_{t+1}
		&\leq \alpha S_t+\gamma E_t+L_d\|w_t\|,
		\label{eq:comparison_control}\\
		E_t
		&\leq \sqrt{\eta^ME_{t-M}^2+D_t}+\sqrt{\eta^ME_{t-M}^2+\beta S_t^2+D_t}
		\label{eq:comparison_estimation}
	\end{align}
	with $\gamma:=\alpha\sqrt{\lambda_{\max}(H_N,P)}+L_e$ and the scheme-dependent parameters $\alpha$ and $\beta$ as summarized in Table~\ref{tab:scheme_parameters}.
	For the sequential scheme, $\beta=0$ corresponds to a cascade, whereas joint optimization results in a feedback interconnection.
	Soft coupling additionally affects the contraction factor $\alpha$ in the control bound.
	For this interconnected system, we consider the small-gain conditions
	\begin{align}
		\alpha &< 1,\label{eq:sg_control}\\
		2\eta^{M/2} &< 1,\label{eq:sg_estimation}\\
		\beta\gamma^2
		&<(1-\alpha)^2(1-2\eta^{M/2}).
		\label{eq:sg_interconnection}
	\end{align}
	Here, \eqref{eq:sg_control} and~\eqref{eq:sg_estimation} ensure contraction of the individual subsystems, while \eqref{eq:sg_interconnection} bounds their interconnection gains.
	
	\begin{thm}\label{thm:stability}
		Let Assumptions~\ref{ass:regularity}--\ref{ass:IOSS} hold.
		Fix $N\geq 1$ and select $M\geq 1$ and, where applicable, $\lambda_e,\lambda_s>0$ such that the small-gain conditions~\eqref{eq:sg_control}--\eqref{eq:sg_interconnection} are satisfied.
		Then, there exist $C_1,C_2,\delta,d>0$ and $\sigma\in(0,1)$ such that, for any initialization satisfying Assumption~\ref{ass:initialization} and admissible disturbances such that
		\begin{equation}\label{eq:initial_condition}
			\max\left\{S_M,\max_{0\leq t < M}E_t\right\}\leq\delta,
			\quad
			\sup_{t\in\mathbb{N}}\max\left\{\|w_t\|,\|v_t\|\right\}\leq d
		\end{equation}
		the optimization problems of the selected scheme are recursively feasible, $x_t\in\mathbb{X}$ and $u_t\in\mathbb{U}$ for all $t\geq M$, and the resulting closed loop satisfies, for all $t\geq M$,
		\begin{align}
			\|x_t\|+\|\hat{x}_t-x_t\|
			&\leq C_1\sigma^{t-M}
			\max\left\{S_M,\max_{0\leq k<M}E_k\right\}\nonumber\\
			&\quad+C_2\sup_{k\in[0,t-1]}
			\max\{\|w_k\|,\|v_k\|\}.
			\label{eq:ISS}
		\end{align}
	\end{thm}

	\input{proof-stability-full}
	
	\begin{rem}
		The joint analysis of MHE and MPC motivates the construction of a Lyapunov function with one-step decrease in the proof of Theorem~\ref{thm:stability}, in contrast to the $M$-step Lyapunov function considered by \citet{Schiller2023c}.
		Note that our construction is also applicable to the robust stability analysis of MHE alone. In line with the discussion in \citet[Sec.~III-B]{Schiller2023c}, it involves the MHE memory through past estimation errors---albeit still admitting a concise analytic expression.
	\end{rem}
	
	\begin{cor}[Design conditions]\label{cor:design}
		Let Assumptions~\ref{ass:regularity}--\ref{ass:IOSS} hold.
		Then, for each of the three schemes considered in Section~\ref{sec:mhe-mpc-schemes} and any fixed $N\geq 1$, there exist design parameters $M\geq 1$ and, where applicable, $\lambda_e,\lambda_s>0$ such that the small-gain conditions~\eqref{eq:sg_control}--\eqref{eq:sg_interconnection} are satisfied.
	\end{cor}
	
	\begin{pf}
		The proof is constructive and follows Table~\ref{tab:design_conditions}.
		For soft coupling, choose $\lambda_s$ sufficiently large to satisfy~\eqref{eq:sg_control}; otherwise, this condition holds directly since $\rho<1$.
		Then, choose $M$ sufficiently large to satisfy~\eqref{eq:sg_estimation} and, for the joint schemes, $\lambda_e$ sufficiently large to satisfy~\eqref{eq:sg_interconnection}, which holds directly for the sequential scheme. \qed
	\end{pf}
	
	\section{Numerical example}
	
	We consider a non-isothermal continuous stirred-tank reactor with an irreversible exothermic reaction: 
	\begin{align*}
		\dot C_A
		&=\frac{q+w}{V}(C_{Af}-C_A)
		-k_0\exp\left(-\frac{E}{RT_R}\right)C_A,\\
		\dot T_R
		&=\frac{q+w}{V}(T_f-T_R)
		-\frac{\Delta H}{\rho_m C_p}
		k_0\exp\left(-\frac{E}{RT_R}\right)C_A\\
		&\quad+\frac{UA}{V\rho_m C_p}(T_c-T_R),\\
		y&=T_R+v.
	\end{align*}
	Here, $C_A$ and $C_{Af}$ denote the reactor and feed concentrations, respectively, and $T_R$ the reactor temperature.
	The control input is the coolant temperature $T_c$; $w,v$ represent a feed flow rate disturbance and measurement noise.
	
	\begin{table}[t]
		\centering
		\caption{Design conditions ($\alpha$ as in Table \ref{tab:scheme_parameters}).}
		\label{tab:design_conditions}
		\renewcommand{\arraystretch}{1.1}
		\vspace*{-1ex}
		\begin{tabularx}{\columnwidth}
			{@{}lc>{\centering\arraybackslash}Xc@{}}
			\toprule
			Scheme & $M$ & $\lambda_e$ & $\lambda_s$\\
			\midrule
			Sequential & \multirow{3}{*}{$4\eta^M<1$}
			& -- & --\\[-0ex]
			Joint hard &
			& \multirow{2}{*}{
				$\displaystyle>\frac{\gamma^2}
				{(1-\alpha)^2(1-2\eta^{M/2})}$}
			& --\\[-0ex]
			Joint soft & &
			& $>{L_s^2}/({1-\rho})$\\
			\bottomrule
		\end{tabularx}
	\end{table}
	
	The model and system parameters are taken from \citet{Henson1993} and were previously considered in the context of output-feedback MPC by \citet{Fang2018}. The code for reproducing the results and verifying the theoretical certificates is available in the accompanying repository.\footnote{
		\href{https://github.com/jdschille/output-feedback-mpc/tree/nmpc2027-submission}
		{\texttt{https://github.com/jdschille/output-feedback-mpc}}
	}
	We set $C_{Af}=0.9\,\mathrm{mol/L}$ and aim to stabilize the open-loop unstable equilibrium $(C_A^{\mathrm{ss}},T_R^{\mathrm{ss}})\approx(0.1445,374.79)$ corresponding to $T_c^{\mathrm{ss}}=311.1\,\mathrm{K}$. We discretize the system using RK4 with a sampling period of $0.05\,\mathrm{min}$ and an integration step size of $0.005\,\mathrm{min}$. We impose the constraints $C_A\in[0.12,0.17]\,\mathrm{mol/L}$, $T_R\in[370,380]\,\mathrm{K}$, $T_c\in[305,317]\,\mathrm{K}$, and $w\in[-10,10]\,\mathrm{L/min}$. To improve numerical conditioning, we shift the equilibrium to the origin and scale the state, input, disturbance, and output deviations by the factors $(64,1/4)$, $1/8$, $1/10$, and $1/5$, respectively. In these coordinates, we choose quadratic costs with $Q_c=I$ and $R_c=1$ for control, and $Q=1$ and $R=8$ for estimation.
	
	We compute a linear terminal feedback law via LQR design, scale the corresponding Riccati solution by 1.25 to obtain~$P_f$, and consider the terminal set $\mathbb{X}_f{\,=\,}\{x{\,\mid\,}\|x\|_{P_f}^2\leq0.3\}$.
	We use semidefinite programming to construct suitable certificates and rigorously verify the corresponding differential matrix inequalities \citep{Koehler2020d,Schiller2023c} using polytopic enclosures of the relevant Jacobians.
	Thus, Assumptions~\ref{ass:regularity}--\ref{ass:IOSS} are satisfied with $\eta{\,=\,}0.65$.
	In particular, since~\eqref{eq:Vf} holds with a quadratic margin, we obtain $H_N{\,=\,}P_f$ for all $N{\;\geq1}$ on $\mathcal{N}{\,=\,}\{x{\;\mid\;}\|x\|_{P_f}{<\,}0.26\}$ using the construction underlying Remark~\ref{rem:regularity_V}.
	Choosing $P_s{\,=\,}P_f$ yields $L_e{\,=\,}8$, $L_s{\,=\,}1.4$, and $L_d{\;=\,}0.44$ by directly verifying~\eqref{eq:L_e}--\eqref{eq:L_d} over the relevant domains.
	Moreover, $\lambda_{\max}(P_f,P){\,\leq\,}37$.
	Furthermore, we verify $V_1(x)\leq\|x\|_{Q_\mathrm{v}}^2$ for all $x\in\mathcal N$ with $\lambda_{\max}(Q_\mathrm{v},Q_c)\leq16.5$. Since $V_N\leq V_1$ by~\eqref{eq:Vf}, we can choose $\rho{\,=\,}0.94$ for all $N\geq1$.
	Thus, $M{\,=\,}14$, $\lambda_e{\,=\,}5{\,\cdot\,10}^5$, and $\lambda_s{\,=\,}200$ satisfy the small-gain conditions \eqref{eq:sg_control}--\eqref{eq:sg_interconnection} for all three schemes considered in Section~\ref{sec:mhe-mpc-schemes}.
	
	To illustrate the effect of coupling estimation and control and, in particular, the potential benefits of joint optimization for short horizons, we deliberately consider $N=1$ and a nominal scenario ($w\equiv v \equiv 0$) in which Assumption~\ref{ass:initialization} holds, but $V_1(x_M){\;=\,}+\infty$.
	Here, the sequential scheme yields an accurate state estimate at $t{\;=\,}M$ but an infeasible control problem.
	In fact, using rigorous interval bounds, we establish that $\|f_0(\hat{x}_M,u)\|_{P_f}^2\geq0.5459>0.3$ for all $u\in\mathbb U$ and every globally optimal MHE estimate $\hat x_M$.
	
	In contrast, both joint optimization problems are feasible at $t=M$.
	With hard coupling, feasibility is achieved at the expense of estimation accuracy, since the estimated state must coincide with a feasible initial state of the nominal MPC problem.
	Soft coupling avoids this restriction by allowing the estimated and nominal initial states to differ, thereby achieving feasibility without compromising estimation accuracy.
	
\begin{figure}[t]
		\centering
		\includegraphics[width=\columnwidth]{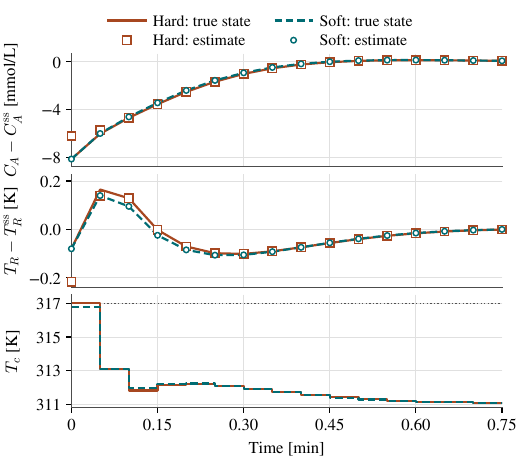}
		\caption{Closed-loop trajectories for hard and soft coupling with $N=1$ ($0.05\,\mathrm{min}$) in the absence of disturbances and measurement noise. Time zero corresponds to $t=M$, at which the sequential scheme is infeasible. \vspace{2.9ex}}
		\label{fig:cstr}
	\end{figure}

	Figure~\ref{fig:cstr} shows the evolution of the closed loop.
	Both joint schemes successfully regulate the system towards the equilibrium while satisfying the constraints at all sampling instants.
	Compared with hard coupling, soft coupling reduces the root mean square estimation error in scaled coordinates by more than three orders of magnitude and the accumulated closed-loop cost by approximately $3.5\%$, evaluated over the entire simulation ($3.25\,\mathrm{min}$).
	Increasing the control horizon to $N=2$ also renders the sequential scheme feasible and results in a lower accumulated closed-loop cost in this example.
	Notably, the considered initialization lies outside the region covered by our local stability guarantees.

	\section{Conclusion}
	
	We have developed a unified theoretical framework for the analysis of sequential and jointly optimized MHE--MPC schemes with hard or soft coupling.
	For all three schemes and any fixed control horizon, the derived small-gain conditions provide constructive guidelines for selecting design parameters that ensure recursive feasibility, constraint satisfaction, and robust stability of the resulting closed loop. The numerical results demonstrate the potential of joint optimization to improve feasibility and of soft coupling to preserve estimation accuracy.
	Future work may address extending the stability analysis beyond the local setting, exploiting the enlarged feasible sets of the joint schemes.
	
	\section*{Declaration of AI use}
	
	The authors used ChatGPT and Codex (OpenAI) to support manuscript preparation, literature research, technical discussions, and the development of numerical code.
	The authors reviewed and verified the resulting content and take full responsibility for the publication.
	
	\balance
	
	\begingroup
		\small

\input{references-extended.bbl}
	\endgroup
	
	\clearpage
	\nobalance
	\appendix
	\input{proof-remark-feedback}

\end{document}

%% file: proof-stability-full.tex

\begin{pf}
	The proof is structured in four parts: we
	(i) construct a Lyapunov function candidate;
	(ii) establish the regional condition in~\eqref{eq:local_condition};
	(iii) prove recursive feasibility and decrease of the Lyapunov function candidate
	by induction; and
	(iv) derive the desired ISS estimate in~\eqref{eq:ISS}.		
	
	\textit{Part (i).} 
	Let $\mu:=\eta^{M/2}$. The small-gain conditions~\eqref{eq:sg_control}--\eqref{eq:sg_interconnection} imply the existence of $r>0$ such that
	\begin{equation}\label{eq:proof_r}
		\frac{\gamma}{1-\alpha}<r,
		\qquad
		\beta r^2<1-2\mu.
	\end{equation}
	Moreover, for $\theta\in(0,1)$, let
	\begin{equation}\label{eq:proof_c_theta}
		c_\theta:= \frac{\mu}{\theta^{M-1}} +\sqrt{\frac{\mu^2}{\theta^{2(M-1)}}+\beta r^2}.
	\end{equation}
	We choose $\theta\in(0,1)$ such that $c_\theta<1$;
	existence of such $\theta$ follows
	from~\eqref{eq:proof_r}, implying that
	\begin{equation*}
		\lim_{\theta\to 1^-}c_\theta =\mu+\sqrt{\mu^2+\beta r^2}<\mu+\sqrt{\mu^2-2\mu+1}=1.
	\end{equation*}
	In combination with the lower bound on $r$ in~\eqref{eq:proof_r}, this implies $\alpha+{\gamma c_\theta}/{r} \leq\alpha+{\gamma}/{r}<1$. Consequently,
	\begin{equation}\label{eq:proof_sigma}
		\sigma:=\max\left\{\theta,c_\theta,
		\alpha+\frac{\gamma c_\theta}{r}\right\}<1.
	\end{equation}
	We define the Lyapunov function candidate
	\begin{equation}\label{eq:Lyapunov}
		\mathcal{L}_t:=
		\max\left\{
		\frac{S_t}{r},
		\max_{j\in[1,M]} \theta^{j-1}E_{t-j}
		\right\}.
	\end{equation}
	Note that $\mathcal{L}_M$ is well-defined due to Assumption~\ref{ass:initialization} and~\eqref{eq:initial_condition}.
	
	\textit{Part (ii).}
	Consider any $t\geq M$ such that $x_k\in\mathbb{X}$ and $u_k\in\mathbb{U}$ for all $k\in[t-M,t-1]$, and $x_t\in\mathbb{X}_N$.
	Then, $\mathcal{L}_t$ is well-defined and finite.
	Moreover, the construction of the candidate solutions in~\eqref{eq:candidate} establishes feasibility of the MHE problem for sequential MHE--MPC and of the joint optimization problems for hard and soft coupling.
	Since $\mathcal{N}$ is an open neighborhood of the origin, we can choose $\varepsilon>0$ such that $\mathcal{B}_\varepsilon:= \{x\in\mathbb{R}^n:\|x\|_G\leq\varepsilon\} \subseteq\mathcal{N}$.
	From the definition of $\mathcal{L}_t$, we have
	\begin{equation}\label{eq:proof_L_lower}
		S_t\leq r\mathcal{L}_t,\qquad
		E_{t-M}\leq{\mathcal{L}_t}/{\theta^{M-1}}.
	\end{equation}
	Applying Lemma~\ref{lem:estimation} thus yields
	\begin{align}
		E_t
		&\leq\sqrt{\frac{\mu^2}{\theta^{2(M-1)}}\mathcal{L}_t^2+D_t}
		+\sqrt{\left(\frac{\mu^2}{\theta^{2(M-1)}}
			+\beta r^2\right)\mathcal{L}_t^2+D_t}\nonumber\\
		&\leq c_\theta\mathcal{L}_t+2\sqrt{D_t},
		\label{eq:proof_estimation_decrease}
	\end{align}
	where the last inequality follows from subadditivity of the square root and the definition of $c_\theta$ in \eqref{eq:proof_c_theta}.
	Due to the definition of $D_t$ in~\eqref{eq:Dt} and $\eta\in(0,1)$, there exists $c_D>0$ such that
	\begin{equation}\label{eq:proof_Dt}
		\sqrt{D_t}
		\leq c_D\sup_{k\in[t-M, t-1]}
		\max\{\|w_k\|,\|v_k\|\}
		\leq c_Dd.
	\end{equation}
	From the quadratic lower bounds of $V_N$ and $W$ and~\eqref{eq:proof_L_lower}--\eqref{eq:proof_Dt}, we thus obtain
	\begin{align}
		\|x_t\|_G+\|\hat{x}_t\|_G
		&\leq 2\|x_t\|_G+\|\hat{x}_t-x_t\|_G\nonumber\\
		&\leq 2\sqrt{\lambda_{\max}(G,Q_c)}S_t
		+\sqrt{\lambda_{\max}(G,P)}E_t\nonumber\\
		&\leq c_1(\mathcal L_t+d)
		\label{eq:proof_c1}
	\end{align}
	for some suitable $c_1>0$.
	If $c_1(\mathcal L_t+d)\leq\varepsilon$, then $x_t,\hat{x}_t\in\mathcal B_\varepsilon\subseteq\mathcal N\subseteq\mathbb X_N$.
	This establishes feasibility of the MPC problem for sequential MHE--MPC.
	
	For any $N\geq 1$, the lower bound of the stage cost and the terminal ingredients imply
	\begin{equation}
		\|\bar{x}^*_{t|t}\|_{Q_c}^2
		+\|\bar{x}^*_{t+1|t}\|_{Q_c}^2
		\leq J_{N,t}^\mathrm{c}(\bar{\mathbf{z}}_t^*).\label{eq:proof_bar_x}
	\end{equation}
	For $N=1$, $\bar{x}^*_{t+1|t}\in\mathbb{X}_f$ and $V_f(x)\geq\ell(x,\kappa_f(x))\geq\|x\|_{Q_c}^2$ for all $x\in\mathbb{X}_f$ by Assumption~\ref{ass:terminal} and $V_f\geq 0$.
	Furthermore, for all three schemes, optimality (specifically,~\eqref{eq:conditional_optimality} for soft coupling) yields $J_{N,t}^\mathrm{c}(\bar{\mathbf{z}}_t^*)\leq V_N(\hat{x}_t)$.
	Since $\hat x_t,0\in\mathcal N$ and $S_N(0)=0$, \eqref{eq:regularity_V} implies	$S_N(\hat x_t)\leq\|\hat x_t\|_{H_N}$. Combining this bound with~\eqref{eq:proof_c1} and \eqref{eq:proof_bar_x}, we obtain
	\begin{align}
		\|\bar{x}^*_{t|t}\|_G
		+\|\bar{x}^*_{t+1|t}\|_G
		&\leq
		\sqrt{2\lambda_{\max}(G,Q_c)}S_N(\hat{x}_t)\nonumber\\
		&\leq
		\sqrt{2\lambda_{\max}(G,Q_c)
			\lambda_{\max}(H_N,G)}
		\|\hat{x}_t\|_G\nonumber\\
		&\leq c_2(\mathcal{L}_t+d) \label{eq:proof_c2}
	\end{align}
	for some suitable $c_2>0$.
	
	Finally, the triangle inequality, Assumption~\ref{ass:regularity}, \eqref{eq:proof_c1}, and \eqref{eq:proof_c2} imply
	\begin{align*}
		\|x_{t+1}\|_G&\leq L_x\|x_t-\bar{x}^*_{t|t}\|_G
		+\|\bar{x}^*_{t+1|t}\|_G+L_w\|w_t\|\\
		&\leq\max\{L_x,1\}(c_1+c_2)(\mathcal L_t+d)+L_wd.
	\end{align*}
	Consequently, there exist $\bar{\mathcal{L}},d>0$ such that, for any such $t$, $\mathcal{L}_t\leq\bar{\mathcal{L}}$ and disturbances bounded by $d$ as in~\eqref{eq:initial_condition} imply feasibility of the optimization problems of the selected scheme and
	\begin{equation*}
		x_t,\hat{x}_t,\bar{x}^*_{t|t}, x_{t+1},\bar{x}^*_{t+1|t} \in\mathcal{B}_\varepsilon,
	\end{equation*}
	thus satisfying condition~\eqref{eq:local_condition}.	
	
	\textit{Part (iii).}
	For the induction step, assume that for some $t\geq M$, $x_k\in\mathbb{X}$ and $u_k\in\mathbb{U}$ for all $k\in[t-M,t-1]$, $x_t\in\mathbb{X}_N$, and $\mathcal{L}_t\leq\bar{\mathcal{L}}$.
	From the second part of this proof, the optimization problems of the selected scheme are feasible and condition~\eqref{eq:local_condition} applies.
	In particular, $x_{t+1}\in\mathcal{N} \subseteq\mathbb{X}_N$, and hence $\mathcal{L}_{t+1}$ is well-defined and finite.
	
	Applying Lemma~\ref{lem:control}, the definition
	of $\mathcal{L}_t$, and \eqref{eq:proof_estimation_decrease}, we obtain
	\begin{align}
		\frac{S_{t+1}}{r}
		&\leq\alpha\mathcal{L}_t
		+\frac{\gamma}{r}E_t
		+\frac{L_d}{r}\|w_t\|\nonumber\\
		&\leq\left(\alpha+\frac{\gamma c_\theta}{r}\right)
		\mathcal{L}_t
		+\frac{2\gamma}{r}\sqrt{D_t}
		+\frac{L_d}{r}\|w_t\|.
		\label{eq:proof_control_decrease}
	\end{align}
	Moreover, by construction of $\mathcal{L}_t$,
	we have
	\begin{equation}\label{eq:proof_shift}
		\theta^j E_{t-j}\leq\theta\mathcal{L}_t,
		\quad j\in[1,M-1].
	\end{equation}
	Introduce
	\begin{equation*}
		\xi_t:=
		2\max\left\{1,\frac{\gamma}{r}\right\}\sqrt{D_t}
		+\frac{L_d}{r}\|w_t\|.
	\end{equation*}
	Then, from~\eqref{eq:proof_estimation_decrease},
	\eqref{eq:proof_control_decrease},
	\eqref{eq:proof_shift}, and the definition of
	$\sigma$ in~\eqref{eq:proof_sigma}, we obtain
	\begin{equation}\label{eq:Lyapunov_decrease}
		\mathcal{L}_{t+1}\leq\sigma\mathcal{L}_t+\xi_t.
	\end{equation}
	Now, due to~\eqref{eq:proof_Dt}, there exists $c_\xi>0$ such that
	\begin{equation}\label{eq:proof_xi}
		\xi_t\leq c_\xi
		\sup_{k\in[t-M,t]}\max\{\|w_k\|,\|v_k\|\}
		\leq c_\xi d.
	\end{equation}
	Decrease $d$, if necessary, such that $c_\xi d\leq(1-\sigma)\bar{\mathcal{L}}$.
	Consequently,~\eqref{eq:Lyapunov_decrease} implies
	\begin{equation*}
		\mathcal{L}_{t+1}
		\leq\sigma\mathcal{L}_t+\xi_t
		\leq\bar{\mathcal{L}}.
	\end{equation*}
	Furthermore, since $x_t\in\mathbb{X}$ and $u_t\in\mathbb{U}$, it follows that $x_k\in\mathbb{X}$ and $u_k\in\mathbb{U}$ for all $k\in[t-M+1,t]$, closing the induction step.
	
	Finally, choosing $\delta\leq\bar{\mathcal{L}}/\max\{1,1/r\}$ yields
	\begin{equation*}
		\mathcal{L}_M
		\leq\max\{1,1/r\}
		\max\left\{S_M,\max_{0\leq t<M}E_t\right\}
		\leq\bar{\mathcal{L}},
	\end{equation*}
	which, together with Assumption~\ref{ass:initialization},
	establishes the induction base.
	Consequently, the optimization problems of the selected scheme are recursively feasible and the resulting closed loop satisfies~\eqref{eq:Lyapunov_decrease} for all $t\geq M$.
	
	\textit{Part (iv).}
	Recursive application of~\eqref{eq:Lyapunov_decrease} yields
	\begin{equation}\label{eq:proof_iv_1}
		\mathcal{L}_t \leq\sigma^{t-M}\mathcal{L}_M +\sum_{k=M}^{t-1}\sigma^{t-k-1}\xi_k, \quad t\geq M.
	\end{equation}
	Using~\eqref{eq:proof_xi} and the geometric series, it follows that
	\begin{equation}\label{eq:proof_iv_2}
		\mathcal{L}_t
		\leq\sigma^{t-M}\mathcal{L}_M
		+\frac{c_\xi}{1-\sigma}
		\sup_{k\in[0,t-1]}
		\max\{\|w_k\|,\|v_k\|\}.
	\end{equation}
	Furthermore, using the quadratic lower bounds of $V_N$ and $W$, the definition of $\mathcal{L}_t$, and~\eqref{eq:proof_estimation_decrease}, we obtain
	\begin{equation}\label{eq:proof_iv_3}
		\|x_t\|+\|\hat{x}_t-x_t\|
		\leq c_3(\mathcal{L}_t+\sqrt{D_t})
	\end{equation}
	for some suitable $c_3>0$.
	Combining~\eqref{eq:proof_iv_2} and~\eqref{eq:proof_iv_3} and using~\eqref{eq:proof_Dt} together with the definition of $\mathcal{L}_M$ yields~\eqref{eq:ISS} for suitable constants $C_1,C_2>0$, concluding the proof. \qed
\end{pf}

%% file: proof-remark-feedback.tex

\section{On the regularity of $S_N$}
\label{app:regularity_V}

Our analysis employs the following elementary lemma.

\begin{lem}[Minkowski-type inequalities]\label{lem:triangle}
	Let $A_i\succeq0$ and let $a_i,b_i$ be vectors
	of compatible dimensions, $i\in[1,m]$. Then,
	\begin{align}
		&\bigg(\sum_{i=1}^m\|a_i+b_i\|_{A_i}^2\bigg)^{\frac12}
		\hspace{-0.5ex}\leq
		\bigg(\sum_{i=1}^m\|a_i\|_{A_i}^2\bigg)^{\frac12}
		\hspace{-0.5ex}+\bigg(\sum_{i=1}^m\|b_i\|_{A_i}^2\bigg)^{\frac12},
		\label{eq:triangle}\\[2ex]
		&\left|
		\bigg(\sum_{i=1}^m\|a_i\|_{A_i}^2\bigg)^{\frac12}
		\hspace{-0.5ex}-\bigg(\sum_{i=1}^m\|b_i\|_{A_i}^2\bigg)^{\frac12}
		\right|\leq
		\bigg(\sum_{i=1}^m\|a_i-b_i\|_{A_i}^2\bigg)^{\frac12}\hspace{-0.7ex}.
		\label{eq:triangle_reverse}
	\end{align}
\end{lem}
\begin{pf}
	Define $A:=\mathrm{diag}(A_1,\ldots,A_m)$, $a:=\mathrm{col}(a_1,\ldots,a_m)$, and $b:=\mathrm{col}(b_1,\ldots,b_m)$. Since $\|a\|_A=\|A^{1/2}a\|$, the claim follows directly from the triangle inequality and the reverse triangle inequality, respectively. \qed
\end{pf}

\subsection{Proof of Lemma~\ref{lem:regularity_V}}

\vspace{-1.5ex}
\begin{pf}
	Fix some $N\geq 1$ and $x\in\mathcal O$. Following \citet[Sec.~2.4.2]{Rawlings2017}, Assumption~\ref{ass:terminal} ensures feasibility of the nominal MPC problem~\eqref{eq:nominal_mpc} at $x$. Let $(x_{0:N}^*,u_{0:N-1}^*)$ denote a corresponding optimal solution with $x^*_0=x$.
	In combination with Assumption~\ref{ass:costs}, we obtain that $V_N(x)\leq V_f(x)\leq \|x\|^2_{Q_f}$.
	The uniform lower bound of the stage cost then leads to $\|x^*_k\|_{Q_\mathrm{c}}\leq \|x\|_{Q_f}$ for all $k\in[0,N]$, where for $k=N$ we additionally use the terminal decrease and $V_f\geq0$.
	Now apply $u^*_{0:N-1}$ to the nominal system initialized at $z$ and denote the generated state sequence by $z'_{0:N}$ with $z'_0=z$. Using this bound and Assumption~\ref{ass:regularity}, we can choose a sufficiently small open neighborhood $\mathcal N\subseteq\mathcal O$ of the origin such that, by induction, for all $x,z\in\mathcal N$, $\|z'_k-x_k^*\|_G\leq L_x^k\|z-x\|_G$ and $x^*_k,z'_k\in\mathcal{O}$ for all $k\in[0,N]$.	
	Hence, $(z'_{0:N},u^*_{0:N-1})$ is feasible for \eqref{eq:nominal_mpc} at~$z$.
	
	Consider the matrices $H_j\succ0$, $j\in[0,N]$, constructed such that $H_0=Q_f$ and~\eqref{eq:Hj} is satisfied for all $x,z\in\mathcal O$, $u\in\mathbb{U}$, and $j\in[0,N-1]$.
	By Assumption~\ref{ass:regularity}, a particular choice is $H_{j+1} = Q_\ell + L_x^2\lambda_{\max}(H_j,G)G$ for all $j\in[0,N-1]$.
	Define $J_x:=V_N(x)$ and $J_z:=J_{N,0}^\mathrm{c}((z'_{0:N},u^*_{0:N-1}))$.
	Thus, by optimality, application of the reverse triangle inequality in~\eqref{eq:triangle_reverse}, Assumption~\ref{ass:costs}, and \eqref{eq:Hj} for $j=N-k-1$, we obtain
	\begin{align*}
		&\sqrt{V_N(z)} - \sqrt{V_N(x)}\\
		&\leq \sqrt{J_z} - \sqrt{J_x}\\
		&\leq \Bigg(\sum_{k=0}^{N-1}\left|\sqrt{\ell(z'_k,u^*_k)}-\sqrt{\ell(x^*_k,u^*_k)}\right|^2 \\
		&\quad\ \ + \left|\sqrt{V_f(z'_N)}-\sqrt{V_f(x^*_N)}\right|^2\Bigg)^{1/2}\nonumber\\
		&\leq  \left(\sum_{k=0}^{N-1}\|z'_k-x^*_k\|^2_{Q_\ell} + \|z'_N-x^*_N\|^2_{Q_f}\right)^{1/2}\\
		&\leq \left(\|z'_{0}-x^*_{0}\|^2_{H_{N}} - \|z'_{N}-x^*_{N}\|^2_{H_{0}} + \|z'_N-x^*_N\|^2_{Q_f}\right)^{1/2}\\
		&= \|z'_{0}-x^*_{0}\|_{H_{N}}
	\end{align*}
	Interchanging $x$ and $z$ establishes the claim. \qed
\end{pf}

\vspace{0.01ex}

\subsection{Establishing a uniform upper bound}
\label{app}

\begin{lem}
	\label{lem:uniform_regularity_V}
	Let Assumption~\ref{ass:terminal} hold. Suppose that $f_0$ is continuously differentiable in a neighborhood of $(0,0)$, $0\in\operatorname{int}(\mathbb U)$, and $\ell(x,u)=\|x\|_{Q_c}^2+\|u\|_{R_c}^2$, $V_f(x)=\|x\|_{P_f}^2$, $Q_c,R_c,P_f\succ0$, and $\kappa_f(x)=K_fx$.
	Then, for any $c>1$, there exists an open neighborhood
	$\mathcal N\subseteq\operatorname{int}(\mathbb X_f)$ of the origin such that
	\begin{equation*}
		|S_N(x)-S_N(z)|\leq\|x-z\|_{cP_f}
		\quad\forall x,z\in\mathcal N,\quad\forall N\geq1.
	\end{equation*}
	If the terminal decrease condition in Assumption~\ref{ass:terminal} holds with a strict quadratic margin, one can take $c=1$.
\end{lem}

\begin{pf}
	Define $A_K(x,u):={\partial f_0}/{\partial x} (x,u) +{\partial f_0}/{\partial u}(x,u)K_f$ and $Q_K:=Q_c+K_f^\top R_cK_f$.
	Linearizing the terminal closed-loop dynamics at the origin and using the quadratic costs, the terminal decrease condition in Assumption~\ref{ass:terminal} yields
	\begin{equation}
		A_K(0,0)^\top P_f A_K(0,0)+Q_K\preceq P_f. \label{eq:app_lyapunov_0}
	\end{equation}
	Let $H:=cP_f$ for any $c>1$. Then, the matrix inequality in~\eqref{eq:app_lyapunov_0} with $P_f$ replaced by $H$ is strict.
	By continuity, there exists a convex neighborhood \(\mathcal D\subseteq\mathbb X\times\mathbb U\) of \((0,0)\) on which
	\begin{equation}\label{eq:app_lyapunov}
		A_K(x,u)^\top HA_K(x,u)+Q_K\preceq H
	\end{equation}
	for all $(x,u)\in\mathcal{D}$.
	
	For $x,z$ in a sufficiently small neighborhood $\mathcal N\subseteq\operatorname{int}(\mathbb X_f)$ of the origin, consider an optimal solution $(x_{0:N}^*,u_{0:N-1}^*)\in\arg V_N(x)$ together with the candidate trajectory initialized at $z'_0=z$ with $z'_{k+1}=f_0(z'_k,u'_k)$, where $u'_k=u_k^*+K_fe_k$ and $e_k:=z'_k-x_k^*$.
	Whenever $(x_k^*,u_k^*),(z'_k,u'_k)\in\mathcal D$, integration along the connecting line segment and Jensen's inequality yield
	\begin{align}
		\|e_{k+1}\|_H^2
		&\leq\int_0^1\|A_K(x_k^*+se_k,u_k^*+sK_fe_k)e_k\|_H^2\,\mathrm ds
		\nonumber\\
		&\leq\|e_k\|_H^2-\|e_k\|_{Q_K}^2,
		\label{eq:app_ek}
	\end{align}
	where the last inequality follows from~\eqref{eq:app_lyapunov}.
	

	Since $V_N(x)\leq V_f(x)$ for all $x\in\mathbb X_f$, we obtain $\|x_k^*\|_{Q_c}\leq \|x\|_{P_f}$ and $\|u_k^*\|_{R_c}\leq\|x\|_{P_f}$, $k\in[0,N-1]$, and $\|x_N^*\|_{P_f}\leq\|x\|_{P_f}$.
	In particular, these bounds are independent of $N$.
	Hence, we can choose $\mathcal N$ sufficiently small, independently of $N$, such that $(x_k^*,u_k^*),(z'_k,u'_k)\in\mathcal D$ whenever $\|e_k\|_H\leq\|x-z\|_H$.
	By convexity of $\mathcal D$, this ensures applicability of \eqref{eq:app_lyapunov} along the entire line segment.
	Since $e_0=z-x$, induction then establishes $\|e_k\|_H\leq\|x-z\|_H$ for all $k\in[0,N]$. Moreover, using $H\succeq P_f$, we obtain $\|z'_N\|_{P_f} \leq\|x\|_{P_f}+\|x-z\|_H$.
	Thus, by choosing $\mathcal N$ sufficiently small, we additionally ensure $z'_N\in\mathbb X_f$, establishing feasibility of $(z'_{0:N},u'_{0:N-1})$ for all $x,z\in\mathcal N$ and all $N\geq1$.
	
	Using optimality, Lemma~\ref{lem:triangle}, $H\succeq P_f$, and summing~\eqref{eq:app_ek} yields
	\begin{align*}
		S_N(z) - S_N(x)
		&\leq \sqrt{J_{N,0}^\mathrm{c}((z'_{0:N},u'_{0:N-1}))} - \sqrt{V_N(x)}\\
		&\leq  \Bigg(\sum_{k=0}^{N-1}\|e_k\|_{Q_K}^2 +\|e_N\|_{P_f}^2\Bigg)^{1/2}\\
		&\leq \|x-z\|_H
	\end{align*}
	Interchanging $x$ and $z$ establishes the claim.
	
	If the terminal decrease condition holds with a strict quadratic margin, then the matrix inequality in~\eqref{eq:app_lyapunov_0} is strict, so that the same arguments apply with $c=1$. \qed
\end{pf}